\pdfoutput=1
\documentclass[conference,10pt]{IEEEtran}
\usepackage{cite}
\usepackage{graphicx}
\usepackage{amsmath,amssymb}
\usepackage{pifont}
\usepackage{enumitem}
\usepackage{xcolor}
\usepackage{booktabs}
\usepackage{xspace}
\usepackage[most]{tcolorbox}
\newtcolorbox{finding}{enhanced, colback=gray!8, colframe=gray!45, boxrule=0.4pt, arc=0pt, boxsep=0pt,
  left=5pt, right=5pt, top=3pt, bottom=3pt, before skip=4pt, after skip=4pt}
\usepackage{url}
\usepackage[hidelinks]{hyperref}
\newcommand{\sys}{ZipBack\xspace}
\begin{document}

\title{ZipBack: Agentic LLM Serving with Lossless KV Compression and Write-Back}
\author{\IEEEauthorblockN{Chanyoung Moon, Jinwoo Jeong, Jeongseob Ahn}
\IEEEauthorblockA{Korea University, Seoul, Republic of Korea\\
rchan02@korea.ac.kr, jwjeong@csl.korea.ac.kr, jsahn@csl.korea.ac.kr}}
\maketitle
\thispagestyle{plain}

\begin{abstract}
LLMs increasingly work as agents that call the model many times per task, and every call resends a growing history. Serving engines reuse the key-value (KV) cache of this history and extend the cache into host memory when GPU memory runs out. However, host memory is becoming scarce and costly. Replaying an agentic SWE-bench trace, we find two regimes. In the \emph{recompute regime}, the working set of active sessions exceeds what the GPU and host tiers hold together, and recomputation severely degrades serving performance. In the \emph{reuse regime}, the working set fits, and only the cost of stores and loads remains. We show that write-through, the default of most engines, makes the host tier inclusive of the GPU tier, so it enters the recompute regime with a smaller working set and needs up to twice the host memory of write-back to meet the same service-level objective (SLO). In the reuse regime, the two policies cost about the same. We then present \sys, a host KV tier that integrates lossless compression into write-back. \sys compresses and decompresses on the GPU with a fixed-length code, using the GPU idle time at each eviction and bounding the GPU resources that decompression takes. Even with compression, its stores and loads are faster than those of native SGLang, and its fixed-size slots let the host tier hold 1.4$\times$ as many tokens. \sys meets the SLO with 2--2.9$\times$ less host memory than write-through, while matching or exceeding the throughput of write-back in the reuse regime.
\end{abstract}


\section{Introduction}
\label{sec:intro}

LLMs are increasingly used as agents. A coding agent reads files, runs tools, and calls the model again after every step~\cite{jimenez2024swebench}, and each call resends the whole history with the latest tool result appended. Prompts therefore grow to tens of thousands of tokens, and each prompt carries the previous one as its prefix. Modern serving engines reuse the key-value (KV) cache of a prefix they have already computed~\cite{kwon2023vllm,zheng2024sglang}, and the prefill cost of an LLM request then depends on whether the KV of its prefix is still cached when the agent returns.

Keeping this KV cached in GPU memory is challenging, because the context grows with every turn and many concurrent sessions share the GPU KV pool. In addition, an agent pauses for every tool call, and while it waits, other sessions push its KV out of GPU memory~\cite{abhyankar2024infercept,pan2025kvflow}. A common approach is to leverage host memory to retain more KV~\cite{vllmoffloaddocs,sglanghicache,cheng2025lmcache,qin2025mooncake}, since loading KV from there is much faster than recomputing it~\cite{gao2024cachedattention,jeong2025flashgen}.

Host memory, however, is becoming scarce for several reasons. First, it has not grown with GPU memory. A DGX H100 has 2\,TB of host memory for 640\,GB of HBM, but a DGX B300 has the same 2\,TB for 2.3\,TB of HBM~\cite{nvidiadgxh100guide,nvidiadgxb300guide}. Second, it is getting more expensive. DRAM contract prices nearly doubled in the first quarter of 2026 alone~\cite{trendforce2026jun}. Third, the KV cache competes with other data for host memory. Serving systems keep LoRA adapters~\cite{sheng2024slora, shi2026elora}, offloaded experts~\cite{chen2025ktransformers}, and Engram embedding tables~\cite{cheng2026engram} there. In ELORA, for example, LoRA adapters and KV caches share host memory, and cold KV is evicted when host memory runs out~\cite{shi2026elora}. A host KV tier for agents should therefore need as little host memory as possible.

A host KV tier affects serving in two ways. It keeps KV from being recomputed, but storing KV to host memory and loading it back has a cost of its own. It is not clear which of the two matters at a given host memory size and workload. We therefore measure this on an agentic SWE-bench trace with different host memory sizes and numbers of sessions, and find two distinct regimes. In the \emph{recompute regime}, the active sessions need more KV than the cache holds, so evicted KV must be recomputed and serving performance collapses. In the \emph{reuse regime}, this \emph{working set} fits and the cost of stores to and loads from the host tier is exposed. We show that the regime in which a server operates depends on its \emph{effective capacity}, the amount of distinct KV that the GPU and host tiers hold together.

\begin{figure}[t]
  \centering
  \includegraphics[width=\linewidth,trim=0 7 0 0,clip]{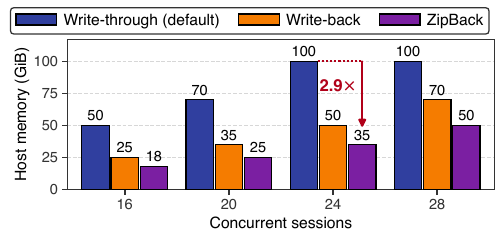}
  \vspace{-0.2in}
  \caption{Minimum host memory with which 95\% of requests meet the SLO (30\,s TTFT and 100\,ms TPOT, from Mooncake~\cite{qin2025mooncake}).}
  \vspace{-0.1in}
  \label{fig:host_needed}
\end{figure}

Even with the same host memory, the effective capacity changes with the write policy, which controls what KV the host tier keeps. We therefore analyze the two write policies that serving engines use. \emph{Write-through}, the default of vLLM~\cite{vllmoffloaddocs}, LMCache~\cite{lmcachelazydocs}, and SGLang~\cite{sglanghicache}, copies KV to host memory as soon as the GPU computes it. The copy overlaps with later forward passes, but the KV cannot be evicted until the copy finishes. The host tier then keeps a copy of all KV on the GPU and is thus inclusive of the GPU tier, so only host memory beyond the size of the GPU KV pool adds effective capacity. \emph{Write-back} copies KV only when the GPU evicts it, so the two tiers hold different KV, but the GPU idles until each copy finishes. Write-through thus enters the recompute regime with a smaller working set than write-back. \autoref{fig:host_needed} shows the minimum host memory with which 95\% of requests meet a latency service-level objective (SLO). At 24 sessions, write-through needs 100~GiB, twice the 50~GiB that write-back needs. In the reuse regime, the two policies cost about the same, with throughput within 1\% of each other, so write-back is the better base for a host tier.

Lossless KV cache compression in the host tier can enlarge the effective capacity further without more host memory. This compression is possible because the 8-bit exponent of a BF16 value carries only about 3 bits of information~\cite{zhang2025dfloat11,hershcovitch2024zipnn,guo2026splitzip}. However, compressing the host tier is challenging for two reasons. First, compression adds its cost to every store and load, and this cost is exposed in the reuse regime. For example, a codec on CPU threads is slow. It can still help in the recompute regime, but it degrades the reuse regime. Second, a codec on the GPU is much faster, but it interferes with the forward pass on the same GPU and delays it.

Based on this analysis, we present \sys, an efficient host KV tier that integrates lossless compression into write-back. To keep stores and loads fast, \sys uses a fixed-length code that the GPU compresses and decompresses in parallel. Even with compression and decompression, its stores and loads are faster than native SGLang stores and loads. In addition, to avoid delaying the forward pass, \sys compresses while the GPU idles during an eviction and limits the GPU resources that decompression uses. \sys also puts every block into a fixed-size slot, so the host tier always holds 1.4$\times$ as many tokens.

We evaluate \sys with Qwen3-14B on two RTX A5000 GPUs, replaying the agentic SWE-bench trace with 8 to 40 concurrent sessions and 18 to 100\,GiB of host memory. Overall, we find that write-back alone needs 1.4--2$\times$ less host memory than the default write-through policy, and that \sys saves another 1.4$\times$ on top of it, 2--2.9$\times$ in total. In the reuse regime, the mean time per output token (TPOT) and the throughput of \sys stay within 3\% of write-back's.

In summary, this paper makes the following contributions.
\begin{itemize}[leftmargin=*,topsep=2pt,itemsep=1pt]
  \item We identify the KV recompute and reuse regimes of agentic serving and use them to analyze the two write policies, write-through and write-back, of a host KV tier. We show that write-through enters the recompute regime with a smaller working set than write-back, and we measure what each policy costs at run time (\autoref{sec:motiv}).
  \item We design \sys, an efficient host KV tier that integrates GPU-based lossless compression into write-back. Its fixed-length code and fixed-size slots give the host tier a predictable 1.4$\times$ token capacity, and its stores and loads are still faster than those of native SGLang (\autoref{sec:design}).
  \item We implement \sys in SGLang as a drop-in host memory pool and evaluate it on a multi-turn agentic SWE-bench trace, where it meets the SLO with 2--2.9$\times$ less host memory than the default write-through policy and negligible runtime overhead in the reuse regime (\autoref{sec:eval}).
\end{itemize}

The rest of this paper is organized as follows. Section~\ref{sec:background} gives the background, and Section~\ref{sec:motiv} analyzes the write policies of a host KV tier. Section~\ref{sec:design} presents \sys, Section~\ref{sec:eval} evaluates it, and Section~\ref{sec:related} discusses related work.

\section{Background}
\label{sec:background}

\subsection{Prefix Caching for Agentic Workloads}
\label{sec:bg_prefix}

An LLM serves a request in two phases. \emph{Prefill} runs the whole prompt through the model in one forward pass and computes key and value (KV) vectors for every prompt token in every layer. \emph{Decode} then generates the output one token per step, and each step attends to the KV of all preceding tokens and appends the KV of the new token. Serving systems keep these vectors in GPU memory as the KV cache~\cite{kwon2023vllm, zheng2024sglang}, so that each decode step does not recompute them. Since the KV of a token depends only on the tokens before it, two prompts that begin with the same tokens have identical KV for that shared prefix. A request that reuses this KV skips prefill for the shared prefix and computes only the remaining tokens, which saves GPU compute and shortens the time to first token (TTFT). When GPU memory runs short, the serving system evicts the cached KV in least recently used (LRU) order.

Agentic workloads make prefix caching more valuable and harder at the same time. In each turn, the agent appends the model reply and the tool result to the previous prompt, so the next prompt shares nearly all of its tokens with the previous one. In the SWE-bench trace~\cite{lmcacheagentic2026,jimenez2024swebench} that we use in this paper, a session has a median of 38 turns, and the average prompt is about 23K tokens long. The KV of such a prompt is large. For Qwen3-14B~\cite{qwen3}, the model we serve, the KV takes 160\,KiB per token in BF16, leading to 3.5\,GiB for a single 23K-token prompt. GPU memory therefore cannot hold the KV of many sessions at once. In addition, the agent runs tools for seconds to minutes between two turns, and during that time, requests from other sessions can push its KV out of GPU memory.

\subsection{Host KV Tiers and Their Write Policies}
\label{sec:bg_hicache}

\begin{figure}[t]
  \centering
  \includegraphics[width=\linewidth]{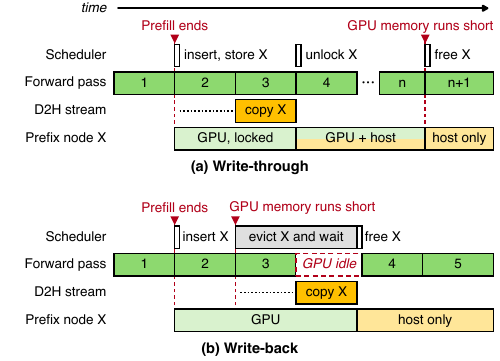}
  \caption{How SGLang HiCache stores a prefix node X, which a prefill has just added to the radix tree, under write-through (a) and write-back (b).}
  \label{fig:policies}
\end{figure}

A host KV tier keeps KV in host memory and loads it back to the GPU when a request matches it. We use the hierarchical cache of SGLang, HiCache~\cite{sglanghicache}, as a running example. SGLang keeps cached prefixes in a radix tree, in which each node stores a segment of tokens and their KV. HiCache allows the KV of each node to reside on the GPU, the host, or both. When a request matches a node that is only on the host, the scheduler allocates GPU pages and loads the KV back before prefill. The \emph{write policy} of the host tier determines when the KV of a node is written to host memory. HiCache offers the two classic cache write policies~\cite{jouppi1993writepolicies}, and \autoref{fig:policies} traces how each of them stores a node {\tt X} that a prefill has just added to the tree.

{\tt write-through} copies every node to host memory as soon as the node enters the tree, which happens after the prefill of a request and again after its last decode step. In \autoref{fig:policies}a, the scheduler inserts {\tt X} when the prefill ends with pass 1. It allocates host space, queues the copy, and locks {\tt X} so that {\tt X} cannot be evicted before its KV reaches host memory. With overlap scheduling, SGLang has already launched pass~2 before it processes the output of pass~1, and pass~2 may still be writing the KV of the last token of {\tt X}. The copy of {\tt X} therefore waits until pass~2 ends, as the dotted line shows, and runs on the device-to-host stream during pass~3. Before pass~4, the scheduler finds the copy done and unlocks {\tt X}, which now resides on both the GPU and the host. When GPU memory runs short before pass~$n{+}1$, evicting {\tt X} only frees its GPU pages, so the forward passes continue without a stall. Thus, {\tt write-through} copies the KV of every computed token to the host once, and its host tier holds a copy of every node on the GPU, which makes it {\it inclusive} of the GPU tier~\cite{zheng2004exclusive}.

{\tt write-back} copies a node to host memory only when the GPU evicts it. In \autoref{fig:policies}b, the scheduler inserts {\tt X} after the prefill but does not copy it. Suppose that while pass 3 runs, the scheduler prepares pass 4 and finds GPU memory short. It picks the least recently used leaves, here {\tt X}, allocates host space, and queues its copy. It then waits for the copy to finish, frees the GPU pages of {\tt X}, and only then launches pass 4, which needs those pages. The GPU therefore idles from the end of pass 3 until the copy finishes, and {\tt X} then resides only on the host. \autoref{tab:engines} compares the write policies of the host KV tiers in four serving engines. 

\subsection{Compression of KV}
\label{sec:bg_comp}

A host tier can use its memory more efficiently by compressing KV. The methods for this are either lossy or lossless.

\noindent \textbf{Lossy compression.}
Lossy methods shrink KV several times at the cost of changing model outputs. The most common approach is quantization, which stores each value in fewer bits~\cite{liu2024kivi,hooper2024kvquant}. CacheGen~\cite{liu2024cachegen} builds on quantization and further encodes KV into a compact bitstream by exploiting the similarity of KV across nearby tokens, which reduces the time to load KV over the network. Among the engines in \autoref{tab:engines}, LMCache offers FP8 and lower-bit quantization for its disk and remote tiers, and TensorRT-LLM can keep cold pages in the 4-bit NVFP4 format~\cite{trtllmkvcompression}.

\begin{table}[t]
  \centering
  \footnotesize
  \caption{Host KV tiers in LLM serving engines and their write policies (\ding{55} not supported).}
  \label{tab:engines}
  \begin{tabular}{@{}l|c|c|c@{}}
    \toprule
    Engine & Write-through & Write-back & Compression \\
    \midrule
    vLLM~\cite{vllmoffloaddocs} & default & opt-in & \ding{55} \\
    LMCache~\cite{lmcachelazydocs} & default & opt-in & lossy (disk, remote) \\
    TensorRT-LLM~\cite{trtllmkvcachedocs} & \ding{55} & default & lossy \\
    SGLang HiCache~\cite{sglanghicache} & default & opt-in & \ding{55} \\
    \bottomrule
  \end{tabular}
\end{table}

\noindent \textbf{Lossless compression.} 
Lossless codes exploit redundancy in data, and in floating-point data, this redundancy is not spread evenly across the bit fields of a value. To quantify this redundancy per bit field, we collect the BF16 KV of Qwen3-14B from 64 SWE-bench sessions, count how often each exponent value and each mantissa value occurs, and compute the Shannon entropy of each distribution~\cite{shannon1948}. This entropy is the fewest bits per value that a code can reach on average when it codes each value independently. The 8 exponent bits have an entropy of only 2.86 bits in keys and 3.42 bits in values, whereas the 7 mantissa bits have 6.97 bits. A lossless code can therefore shorten the exponent to less than half its width but can barely shorten the mantissa. Prior work reports the same pattern for BF16 weights~\cite{zhang2025dfloat11,hershcovitch2024zipnn}.

Exponents can be shortened in two ways. \emph{Entropy coders}~\cite{zhang2025dfloat11,dietgpu} give frequent symbols shorter codes of variable length and compress the most, whereas \emph{fixed-length codes}~\cite{guo2026splitzip,zipserv2026} give the common symbols short codes of one length and store rare symbols as exceptions, which trades some compression ratio for simple, parallel decoding.

\section{Analysis of Host KV Tier for Agentic Serving}
\label{sec:motiv}

Write-through stores KV while the forward pass runs, but its host tier holds copies of KV that is still on the GPU. Write-back stores only evicted KV, but the GPU idles during each eviction. To our knowledge, no prior study quantifies how much either cost affects agentic serving performance (i.e., throughput and latency). Most engines nevertheless default to write-through (\autoref{tab:engines}), which raises the question of whether it is in fact the better policy. To answer it, we replay the agentic SWE-bench trace on SGLang with Qwen3-14B on two RTX A5000 GPUs with 24\,GB of memory each (\autoref{sec:eval_setup}) for both policies. We vary the number of concurrent sessions from 12 to 40 and the size of the host KV tier from 18 to 100\,GiB. 

\subsection{Two Regimes of Agentic Serving}
\label{sec:motiv_regimes}

\begin{figure}[t]
  \centering
  \includegraphics[width=\linewidth]{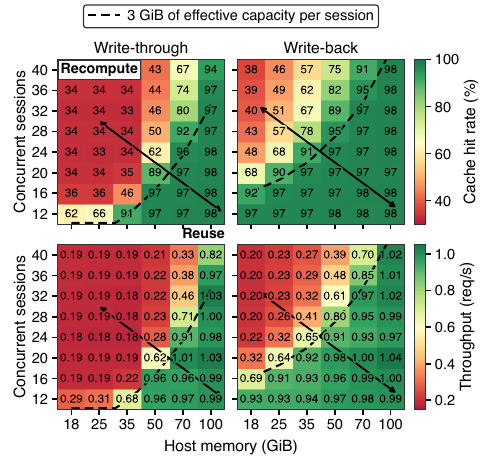}
  \caption{Cache hit rate (top) and throughput (bottom) of each run.}
  \label{fig:regimes}
\end{figure}

We first look at where serving performance changes. \autoref{fig:regimes} shows the cache hit rate and the throughput of every run. The hit rate is the share of prompt tokens served from the GPU or host tier, so it shows how much recomputation the cache avoids.
Under both policies, the throughput follows the hit rate. Where the hit rate is at least 95\%, the server handles 0.85 to 1.04 requests per second. Where it is lower, the throughput falls with it, down to 0.18 requests per second at a hit rate of 34\%. The write policy does not change this relation. With 25\,GiB and 20 sessions, the hit rate is 34\% under write-through and 90\% under write-back, and the throughput is 0.19 and 0.64 requests per second. Therefore, serving performance depends mainly on the hit rate.

A cache miss is costly in two ways. Recomputing 1K prompt tokens takes 270\,ms of forward time in our setup,  60$\times$ longer than loading their KV from host memory (4.5\,ms). Recomputation also delays other requests, because SGLang computes a prompt in chunks of 4,096 tokens and the decode steps of running requests stall while each chunk runs.

The hit rate in turn follows how much distinct KV the server can hold. We call this amount the \emph{effective capacity}. For a GPU pool of $G$ and a host tier of $H$, it is about $\max(G, H)$ under write-through, because its host tier holds copies of the KV on the GPU, and $G + H$ under write-back. The hit rate stays above 95\% while the server has about 3\,GiB of effective capacity per session (the dashed lines in \autoref{fig:regimes}). In other words, the hit rate stays high while each session can keep about one prompt's worth of KV, since an average prompt of the trace takes 3.6\,GiB.

We call the KV of the active sessions the \emph{working set}. In the \emph{reuse regime}, the working set fits in the effective capacity, and almost every prompt token hits the cache. In the \emph{recompute regime}, the working set exceeds the effective capacity, and evicted KV should be recomputed. The two regimes ask different things of a host tier. In the recompute regime, a host tier has to provide more effective capacity, whereas in the reuse regime, it shoud keep the overhead of stores and loads low.

\begin{finding}
\noindent\textbf{Finding 1.} Serving performance depends mostly on whether the working set fits in the effective capacity. If it does not (the \emph{recompute regime}), recomputation severely degrades throughput. If it does (the \emph{reuse regime}), only the cost of stores and loads remains.
\end{finding}

\subsection{Write-Through versus Write-Back}
\label{sec:motiv_wt}
\label{sec:motiv_cost}

\begin{figure}[t]
  \centering
  \includegraphics[width=\linewidth,trim=0 7 0 0,clip]{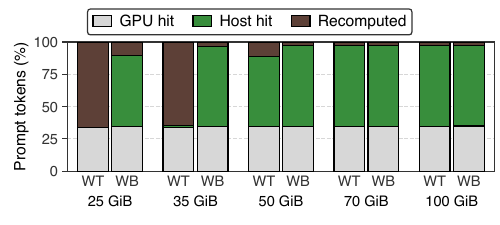}
  \caption{Source of the prompt tokens at 20 concurrent sessions under write-through (WT) and write-back (WB).}
  \label{fig:token_sources}
\end{figure}

\begin{table}[t]
  \centering
  \footnotesize
  \caption{Costs of the write policies (100\,GiB, 16 sessions).}
  \label{tab:wtwb_cost}
  \setlength{\tabcolsep}{4pt}
  \begin{tabular}{@{}lrr@{}}
    \toprule
     & Write-through & Write-back \\
    \midrule
    Mean delay per request due to evictions & 0.01\,s & 0.43\,s \\
    Mean delay per request due to the lock & 0.55\,s & 0\,s \\
    Running requests (time-weighted mean) & 8.4 & 9.3 \\
    Throughput & 0.99\,req/s & 1.00\,req/s \\
    \bottomrule
  \end{tabular}
\end{table}

The two write policies turn the same host memory into very different amounts of effective capacity, but how much this difference affects agentic serving has not been quantified. Since write-through fills the host tier with copies of the KV that is still on the GPU, a host tier smaller than the GPU pool adds no effective capacity at all. To quantify this difference, \autoref{fig:token_sources} breaks down the prompt tokens by the source of their KV at 20 concurrent sessions and host KV tiers of 25 to 100\,GiB. With a 25\,GiB host KV tier, write-through serves none of the prompt tokens from the host tier and recomputes 66\% of them. In contrast, write-back fills the same 25\,GiB with evicted KV, serves 55\% of the tokens from it, and recomputes only 10\%. This gap leads to a large difference in serving performance, as write-back handles 0.64 requests per second while write-through handles only 0.19. Selective write-through, a variant in SGLang that copies a node only on its second hit, still duplicates KV and handles only 0.24 requests per second at 16 sessions, compared with 0.91 under write-back. Therefore, write-back uses host memory more efficiently than write-through and shrinks the recompute regime.

However, write-back may not be better in the reuse regime, where both write policies reach the same hit rate and only the cost of stores and loads remains. \autoref{tab:wtwb_cost} compares the two write policies with 100\,GiB of host KV tier and 16 sessions, where both reuse 97.5\% of the prompt tokens. The cost of write-back is the time the GPU sits idle while evicted KV is copied to host memory. We measure this idle time with CUDA events before each forward pass that follows an eviction. On average, the idle time delays each request by 0.43\,s.

Write-through avoids this idle time, but pays through its lock. When a request finishes, the copy of its last tokens locks its whole context, so the scheduler often fails to make room for a waiting request. Since SGLang retries only after another request finishes, the waiting request stays in the queue even after the lock is released. On average, a request waits 0.55\,s although the GPU already has room for it. As a result, the mean TTFT is 19\% higher than under write-back. The lock also leaves fewer requests decoding at once, so the mean TPOT is 8\% lower. Overall, the two costs are about equal in the reuse regime. With 100\,GiB of host memory and up to 32 sessions, the throughput of the two write policies differs by at most 1\%.

\begin{finding}
\noindent\textbf{Finding 2.} The write-through policy that most serving engines use by default uses host memory inefficiently. It enters the recompute regime with a smaller working set than write-back, while the two policies cost about the same in the reuse regime.
\end{finding}

\subsection{Challenges of Compressing the Host Tier}
\label{sec:motiv_challenges}

Finding~1 shows that the recompute regime calls for more effective capacity, and Finding~2 makes write-back, whose effective capacity is $G + H$, the better base. Compressing the KV in host memory by a ratio of $r$ raises it to $G + rH$ without more host memory, and the exponent of BF16 KV leaves room for this (\autoref{sec:bg_comp}). However, compression adds work to every store and load. This raises two challenges.

\noindent \textbf{C1: Compression should remain fast.} 
A compressed host tier gains hits only in the recompute regime. In the reuse regime, it pays for the codec on every store and load and gains nothing. A codec on CPU threads is too slow for this. With 8 threads per GPU, it takes 310\,ms to load 20K tokens, whereas the native load of SGLang takes 67\,ms, and the codec lowers the throughput by 20\%.

\noindent \textbf{C2: Compression should minimize the interference.}
A codec on the GPU is fast, but it shares the GPU with the forward pass. A decompression kernel that occupies every SM leaves no SM for a concurrent decode step until the load ends, delaying the step by 57\,ms. The codec should therefore be fast and still keep its interference with the forward pass small.

Existing codes do not address both. Entropy coders decode their values one after another (C1). A fixed-length code decodes in parallel, but running it on the GPU raises C2. Section~\ref{sec:design} presents how \sys addresses each challenge.

\section{\sys}
\label{sec:design}

\begin{figure*}[t]
  \centering
  \includegraphics[width=\textwidth]{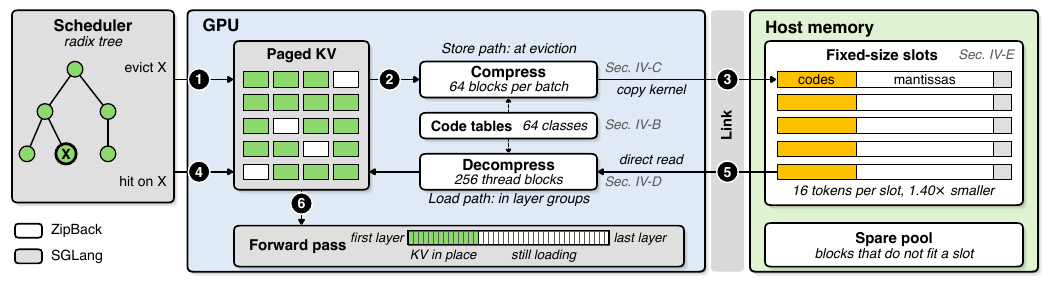}
  \caption{Overview of \sys. Steps 1--3 store an evicted node along the upper lane, and steps 4--6 load it back along the lower lane.}
  \label{fig:overview}
\end{figure*}

\subsection{Overview}

To hold more KV in limited host memory while keeping the cost of evictions low, we design \sys. \sys builds on write-back, which stores KV only at eviction from the GPU, so the host KV tier is not inclusive of the GPU tier and extends the effective capacity. \sys also integrates a lossless codec into the KV path between the GPU and host memory, so that each token takes less space in the host tier and fewer bytes move over PCIe. 

\autoref{fig:overview} presents an overview of \sys. On the store path, \ding{182}  write-back eviction picks the least recently used leaves, such as node {\tt X}, when an allocation finds GPU memory short. \ding{183}  \sys compresses the KV of {\tt X} on the GPU with per-channel-class code tables (\autoref{sec:design_code}). Since the forward pass already waits for a write-back store, the codec can use every SM without slowing a forward pass down, and it shortens the store by writing fewer bytes (\autoref{sec:design_write}). \ding{184} One copy kernel writes the compressed blocks into fixed-size slots in pinned host memory, and the GPU pages of {\tt X} are freed.

On the load path, \ding{185}  a later request matches {\tt X} on the host, and the scheduler allocates GPU pages and starts a load. \ding{186} \sys reads the slots of {\tt X} directly from host memory and decompresses them into the pages in a single pass, one layer group at a time. Unlike a store, a load runs beside the forward pass of other requests, so \sys bounds the number of thread blocks of this kernel (\autoref{sec:design_load}). \ding{187}  The forward pass computes each layer as soon as its KV is in place.

\subsection{Compression Scheme}
\label{sec:design_code}

\begin{figure}[t]
  \centering
  \includegraphics[width=\linewidth]{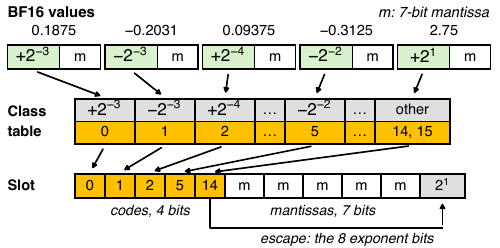}
  \caption{The exponent code on five values of one channel class.}
  \label{fig:code}
\end{figure}

\autoref{sec:bg_comp} shows that the 8 exponent bits of a BF16 value carry about 3 bits of information, whereas the 7 mantissa bits can barely be shortened. \sys therefore keeps the mantissa uncompressed and codes only the sign and exponent. The next question is which code to use. To be fast on the GPU, the code needs enough parallelism in 
compression and decompression (C1), and while meeting this requirement, it should compress as much as possible to extend the effective capacity.

\begin{table}[t]
  \centering
  \footnotesize
  \caption{Compression ratio of codes on the BF16 KV of SWE-bench.}
  \label{tab:codes}
  \begin{tabular}{@{}lr@{}}
    \toprule
    Code & Ratio \\
    \midrule
    \multicolumn{2}{@{}l}{\emph{Variable-length codes}} \\
    \quad Huffman on the exponent (DFloat11) & 1.483 \\
    \quad rANS on sign and exponent & 1.481 \\
    \quad zstd on the bytes & 1.248 \\
    \midrule
    \multicolumn{2}{@{}l}{\emph{Fixed-length codes}} \\
    \quad SplitZip: 4-bit exponent, one table for K and V each & 1.331 \\
    \quad ZipServ: 3-bit exponent, one table per layer & 1.407 \\
    \midrule
    \multicolumn{2}{@{}l}{\emph{\sys: 4-bit sign and exponent, one table per}} \\
    \quad model & 1.325 \\
    \quad layer and K/V (80 tables) & 1.408 \\
    \quad channel (81,920 tables) & 1.421 \\
    \quad channel class (64 tables) & 1.422 \\
    \bottomrule
  \end{tabular}
\end{table}

\autoref{tab:codes} compares existing codes on the BF16 KV of the SWE-bench prompts. Variable-length codes compress the most. A Huffman code on the exponent, as in DFloat11~\cite{zhang2025dfloat11}, and our rANS codec~\cite{duda2013ans} both achieve 1.48$\times$ compression. However, a value of such a code can be located only after the values before it are decoded, and the size of the compressed data depends on its content. A general-purpose compressor such as zstd also produces output of variable length and reaches only 1.25$\times$. Fixed-length codes avoid both problems. SplitZip~\cite{guo2026splitzip} gives the 16 most frequent exponents a 4-bit code. Since it is built for transfer speed, it keeps the sign and the mantissa as one byte, so a value takes at least 12 bits and the ratio stays at 1.33$\times$. ZipServ~\cite{zipserv2026} uses a 3-bit code with one table per layer and reaches 1.41$\times$.

\sys uses a fixed-length code of its own, which \autoref{fig:code} shows on five values. It treats the sign and the exponent as one 9-bit symbol. Each \emph{channel class}, a group of channels with similar exponent statistics, has a table that maps its 14 most frequent symbols to the 4-bit codes 0 to 13. Codes 14 and 15 are escapes~\cite{zukowski2006pfor} that carry the sign, and the 8 exponent bits of an escaped value go to a separate escape byte. A 16-bit value thus takes 11 bits, or 19 bits when it escapes. Every code sits at a fixed 4-bit position and every mantissa at a fixed 7-bit position, so a GPU thread decodes its value with one lookup.

How the tables are divided matters as much as the code itself. Exponent statistics differ between layers, between keys and values, and between the channels of a KV head. One table for the whole model reaches only 1.33$\times$, and one table for each layer and for keys and values (80 tables) reaches 1.41$\times$. One table per channel reaches 1.42$\times$ but needs 81,920 tables. Instead, \sys groups the channels of the model into 64 channel classes by k-means on their symbol histogram and keeps one table per class. We build the tables offline from the KV that the model computes on a public text corpus. With them, the code reaches 1.42$\times$. The channel-class tables also keep the compression ratio nearly the same from block to block, as fixed-size slots need. \sys thus reaches the highest ratio of the fixed-length codes in \autoref{tab:codes}, only 4\% below the variable-length codes, and it decodes every value in parallel.

\subsection{Compressing at Eviction}
\label{sec:design_write}

As explained in \autoref{sec:motiv_cost}, the GPU idles while a write-back store runs, so compression should not make the store slower (C1). However, this idle time also offers an opportunity. Since no forward pass runs during the store, every SM of the GPU is free for compression. \sys therefore compresses a block on the GPU when it is evicted. CPU threads could also compress, but they are too slow. When we run the same code on 8 CPU threads per GPU, a 20K-token store takes 2.5 times as long as the native store of SGLang.

\sys groups the KV into blocks that each hold 16 tokens of all layers, and it compresses 64 blocks at a time on the device-to-host stream. One kernel writes the 4-bit codes and counts the escapes in each layer, and a prefix sum turns these counts into the offset of each layer in the escape area. Then, two more kernels write the escape bytes and pack the mantissas. Finally, one copy kernel writes each finished batch into fixed-size slots in pinned host memory.

Even with this extra work, the store becomes faster. The default store of SGLang gathers 64 tokens at a time into a staging buffer and copies each batch with the copy engine. \sys instead writes 1,024 tokens per batch directly into pinned host memory with one kernel, which makes the copy much faster. Moving 1.40$\times$ fewer bytes then offsets most of the time that compression takes. As a result, a store of \sys takes about half the time of the default store.

\subsection{Decompressing During the Load}
\label{sec:design_load}

\begin{figure}[t]
  \centering
  \includegraphics[width=\linewidth]{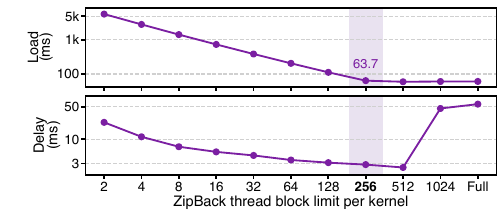}
  \caption{Time for one 20K-token \sys load and delay added to a synthetic forward pass.}
  \vspace{-0.1in}
  \label{fig:decomp}
\end{figure}

SGLang loads KV back layer by layer. The forward pass of the batch that needs the KV waits only for the layer it is about to compute, so loading and computing overlap. By default, SGLang copies each layer with GPU kernels that read pinned host memory through unified virtual addressing (UVA), and it reports that these kernels are up to 3$\times$ faster than {\tt cudaMemcpyAsync}~\cite{sglanghicache}. These kernels share the SMs with the forward pass of other requests, so SGLang launches its copy kernel with only two thread blocks to limit the interference.
\sys extends this copy kernel to decompress as it copies. The extended kernel reads the slots directly from pinned host memory and writes BF16 values into the GPU KV pages, so copying and decompressing take a single pass, with no staging buffer in GPU memory. The 1.40$\times$ fewer bytes that a load moves pay for the decompression.

To keep the load fast (C1), \sys does not launch a kernel in every per-layer call, as a direct port of the SGLang copy would. Forty small kernels per load are delayed by the forward pass beside them, and such a load takes 14--20\% more GPU time than a native load in end-to-end serving. \sys instead decompresses the 40 layers in 9 \emph{layer groups}. The first groups hold one layer each, so the forward pass still starts as soon as layer 0 is in place. Larger groups hold more layers, since the forward pass needs them only later. With layer groups, a load takes 5--8\% less GPU time than a native load.

The extended kernels also compete with the forward pass for SMs (C2). Like SGLang, \sys limits the number of thread blocks to reduce interference. However, decompression requires more parallelism than copying. With only two thread blocks, \sys takes 5.7 seconds to load 20K tokens. At the other extreme, a \emph{full grid} with one thread block per KV block and layer delays a concurrent forward pass by 57\,ms. As \autoref{fig:decomp} shows, load time falls rapidly as the grid grows and then levels off, whereas interference increases sharply with larger grids. \sys therefore uses a persistent \emph{bounded grid} of up to 256 thread blocks per kernel, each of which loops over its share of the KV blocks.

\subsection{Host Memory Management with Fixed-Size Slots}
\label{sec:design_slot}

Each escaped exponent adds one byte to a compressed block. To avoid fragmentation, \sys allocates a fixed-size slot for each 16-token block. We size each slot for a compression ratio of 1.40$\times$, slightly below the 1.42$\times$ average (\autoref{tab:codes}), to leave room for blocks with more escapes. In our runs, only 0.01--0.11\% of the stored blocks do not fit their slot, and \sys keeps the data of these blocks uncompressed in a small \emph{spare pool}. The host tier thus holds 1.4$\times$ as many tokens, and HiCache manages it in tokens as before.

\section{Evaluation}
\label{sec:eval}

\begin{figure*}[t]
  \centering
  \includegraphics[width=\textwidth]{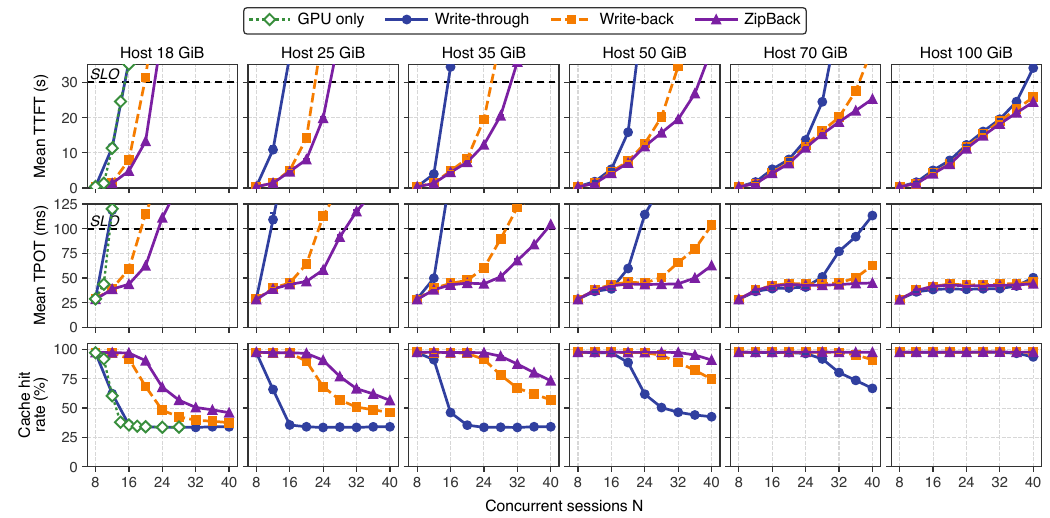}
  \vspace{-0.2in}
  \caption{Mean TTFT, mean TPOT, and cache hit rate as the number of concurrent sessions grows, for each host memory size.}
  \label{fig:latency}
\end{figure*}

\subsection{Experimental Setup}
\label{sec:eval_setup}

\begin{table}[t]
  \centering
  \footnotesize
  \caption{System configuration and workload.}
  \label{tab:setup}
  \begin{tabular}{@{}ll@{}}
    \toprule
    GPUs & 2$\times$ RTX A5000 (24\,GB), PCIe Gen4 x16 \\
    CPU & Intel Xeon Gold 5416S \\
    Serving engine & SGLang (main, Nov 4, 2026), HiCache \\
    Model & Qwen3-14B-AWQ, TP 2, BF16 activations and KV \\
    Context & 131,072 tokens (YaRN, factor 4) \\
    GPU KV pool & 201,464 tokens = 30.7\,GiB (160\,KiB per token) \\
    Host memory & 18, 25, 35, 50, 70, 100\,GiB (0.59--3.25$\times$ GPU pool) \\
    \midrule
    Trace & LMCache SWE-bench: 665 sessions, 23,356 turns \\
    Turns per session & median 38 (min 5, max 50) \\
    Client & closed loop, $N$ = 8--40 concurrent sessions \\
    Run length & 1,000 requests \\
    \bottomrule
  \end{tabular}
\end{table}

\noindent \textbf{System.} We implement \sys in SGLang as a drop-in replacement for the host memory pool of HiCache, in about 800 lines of Python and Triton~\cite{tillet2019triton}. We also implement a verification mode and confirm that every loaded block matches the original KV bit for bit. \autoref{tab:setup} lists the system configuration and the workload. We serve Qwen3-14B with 4-bit AWQ weights~\cite{lin2024awq}, BF16 activations, and a BF16 KV cache, using tensor parallelism across two NVLink-connected RTX A5000 GPUs. The GPU KV pool holds 201,464 tokens. All other settings, including scheduling, eviction, page size, host layout, and I/O, follow the SGLang defaults.

\noindent \textbf{Workload.} We replay the SWE-bench part of the LMCache agentic dataset~\cite{lmcacheagentic2026}, trajectories of the OpenHands CodeAct agent on SWE-bench Verified tasks~\cite{jimenez2024swebench}, with an in-house client. For each turn of each session, the trace records the prompt, the output length, and the time the agent spent before the next turn. Each of $N$ clients replays one session at a time, turn by turn, and sends the next turn the recorded time after the previous response arrives. When its session ends, the client takes the next unplayed session in trace order. To start each run from a warm, mixed state, each client begins its first session at a random turn between 0 and 30 and first sends the turn before it once as an unmeasured warm-up. We exclude the 3 of 665 sessions that have a gap longer than 360\,s between turns. Each request generates its recorded output length, and each run measures 1,000 requests.

\noindent \textbf{Baselines.} We compare \sys with the two write policies of HiCache at the same host memory size. Write-through (WT) is the SGLang default, and write-back (WB) is the policy that \sys builds on. As a reference, we also run SGLang with no host KV tier (GPU-only).

\noindent \textbf{Metrics.} We report the mean TTFT and the mean TPOT over requests. We also report the cache hit rate and the SLO attainment, the share of requests whose TTFT is at most 30\,s and whose TPOT is at most 100\,ms. The two thresholds come from Mooncake~\cite{qin2025mooncake} for a production trace with long contexts.

\subsection{Serving Performance}
\label{sec:eval_perf}
\label{sec:eval_host}

We first compare how well write-through, write-back, and compressed write-back serve in the two regimes. \autoref{fig:latency} shows the mean TTFT, the mean TPOT, and the cache hit rate as the number of concurrent sessions grows, with one column per host memory size. In the recompute regime, \sys keeps serving performance high where the other two policies cannot. With 18\,GiB and 16 sessions, the mean TTFT under write-through is 35.9\,s, nearly the same as the 35.1\,s of a run without a host KV tier. An 18\,GiB host KV tier is smaller than the GPU KV pool, so under write-through it adds no effective capacity.  Write-back lowers the mean TTFT to 7.9\,s, and \sys lowers it further to 4.8\,s with 4.9$\times$ the throughput of write-through. \sys also lowers TPOT. With 70\,GiB and 40 sessions, the mean TPOT is 63\,ms under write-back but 45\,ms under \sys.

\begin{figure}[t]
  \centering
  \includegraphics[width=\linewidth]{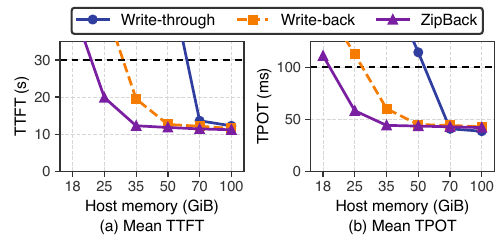}
  \caption{Mean TTFT and mean TPOT with 24 concurrent sessions.}
  \vspace{-0.1in}
  \label{fig:one_load}
\end{figure}

As a result, \sys serves more sessions with the same host memory, or the same sessions with less host memory. With 25\,GiB, \sys keeps at least 95\% of the requests within the SLO up to 20 sessions, against 16 under write-back and 8 under write-through. \autoref{fig:host_needed} shows the smallest host memory, among the six sizes we measured, with which each policy keeps 95\% of the requests within the SLO. From 16 to 28 sessions, write-through needs 50, 70, 100, and 100\,GiB, write-back 25, 35, 50, and 70\,GiB, and \sys 18, 25, 35, and 50\,GiB. \sys thus needs 2--2.9$\times$ less host memory than write-through. \autoref{fig:one_load} shows the saving at a fixed load of 24 sessions. \sys with 25\,GiB serves as well as write-back with 35\,GiB, with a mean TTFT of 19.8\,s against 19.5\,s and a mean TPOT of 58\,ms against 60\,ms. Compression thus has the same effect as adding 1.4$\times$ the host memory.

This saving does not cost performance in the reuse regime. With 100\,GiB and up to 28 sessions, all three policies reach the same hit rate of 97.5\%, so compression brings no gain and can only add cost. Nevertheless, \sys performs at least as well as write-back at almost every point. From 12 to 28 sessions, its mean TPOT is 0.2--2.7\% lower and its throughput is 0.1--2.7\% higher. Its mean TTFT is 1.3\% higher at 12 sessions and 1.1--4.0\% lower from 16 to 28.

\subsection{Performance Analysis}
\label{sec:eval_cost}

We now analyze why \sys improves the recompute regime without slowing down the reuse regime.

\noindent \textbf{\sys recomputes fewer tokens.} The gain in the recompute regime comes from the larger effective capacity. Since the same host memory holds 1.4$\times$ as many tokens, \sys enters the recompute regime later than write-back. The bottom row of \autoref{fig:latency} shows this. With 18\,GiB and 16 sessions, the hit rate is 36\% under write-through, 92\% under write-back, and 97\% under \sys. Fewer recomputed tokens shorten TTFT directly. They also lower TPOT, because fewer recomputed prompt chunks hold back the decode steps.

\suppressfloats[t]%
\begin{figure}[t]
  \centering
  \includegraphics[width=\linewidth]{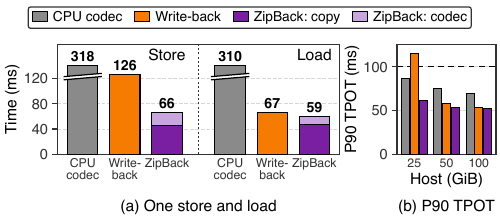}
  \vspace{-0.2in}
  \caption{Time of one 20,480-token store and load (a), and P90 TPOT with 20 concurrent sessions (b).}
  \vspace{-0.1in}
  \label{fig:breakdown}
\end{figure}

\begin{figure}[t]
  \centering
  \includegraphics[width=\linewidth]{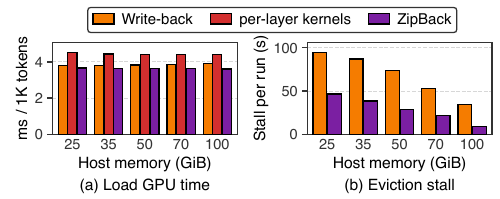}
  \vspace{-0.2in}
  \caption{GPU time of loads (a) and eviction stall (b).}
  \vspace{-0.1in}
  \label{fig:cost}
\end{figure}

\noindent \textbf{\sys shortens the eviction stall.} In the reuse regime, there is no recomputation left to avoid, so the cost of stores and loads matters. Under write-back, every store makes the GPU wait during an eviction (\autoref{sec:motiv_wt}), and \sys shortens this wait. \autoref{fig:breakdown}a shows the time to store and load 20,480 tokens, a typical size in our runs, on one A5000. \sys stores them in 66\,ms, of which compression takes 21\,ms and the copy of the compressed bytes 46\,ms. The default write-back store of SGLang takes 126\,ms, because it copies the tokens in rounds of 64 through a staging buffer. In \sys, copying 1.40$\times$ fewer bytes saves almost as much time as compression costs. 
\autoref{fig:cost}b shows that in end-to-end serving, the faster stores reduce the GPU idle time during evictions by 51--75\% across the host sizes. With 100\,GiB and 16 sessions, evictions therefore delay each request by only 0.12\,s on average, against 0.43\,s under write-back.

\noindent \textbf{\sys also loads KV faster.} A load has to decompress the KV, but it also moves 1.40$\times$ fewer bytes. As a result, \autoref{fig:breakdown}a shows that \sys loads the 20,480 tokens in 59\,ms, against 67\,ms for the native load. \autoref{fig:cost}a shows that the same holds in end-to-end serving, where a load takes 3.6--3.7\,ms of GPU time per 1K tokens under \sys and 3.8--3.9\,ms under write-back. This advantage depends on the layer groups (\autoref{sec:design_load}). With one kernel per layer, the same load takes 4.4--4.5\,ms, more than a native load. The load also barely disturbs the forward pass beside it. When we run it alongside a synthetic forward pass that reads memory like a decode step, the bounded grid delays the pass by only 2.8\,ms, against 57\,ms for the full grid and 5.6\,ms for the SGLang copy kernel.

\noindent \textbf{A CPU codec is too slow.} Compressing on CPU threads would avoid this interference. To see whether it is an alternative, we run the same code and slots on 8 CPU threads per GPU. As \autoref{fig:breakdown}a shows, a store of 20,480 tokens then takes 318\,ms and a load 310\,ms. \autoref{fig:breakdown}b shows what this cost does to the 90th-percentile TPOT with 20 sessions. In the reuse regime with 100\,GiB, the CPU codec is worse than uncompressed write-back, with a P90 TPOT of 69\,ms against 54\,ms and 20\% lower throughput. In the recompute regime with 25\,GiB, the larger capacity outweighs this cost, and its P90 TPOT is 86\,ms against 115\,ms. \sys avoids this trade-off, as its P90 TPOT is the lowest at both points, 53 and 61\,ms.

\section{Related Work}
\label{sec:related}

\noindent \textbf{KV in host memory.} Pensieve~\cite{yu2025pensieve}, CachedAttention~\cite{gao2024cachedattention}, and FlashGen~\cite{jeong2025flashgen} keep the KV of multi-turn conversations in host memory or SSDs, and Mooncake~\cite{qin2025mooncake} builds a disaggregated KV pool from the CPU memory and SSDs of a GPU cluster. Strata~\cite{strata2025} extends the hierarchical cache of SGLang for long contexts and confines its I/O kernel to a few thread blocks to minimize interference between the forward pass and KV copies. InfiniGen~\cite{lee2024infinigen} keeps the KV of running requests in host memory and fetches only the entries that the next layer is likely to need. InferCept~\cite{abhyankar2024infercept}, KVFlow~\cite{pan2025kvflow}, and Continuum~\cite{li2026continuum} choose which KV to keep, prefetch, or pin while an agent waits for a tool. These systems store uncompressed KV in their host tiers. \sys stores it compressed and is complementary to how they place and move it.

\vspace{0.1in}
\noindent \textbf{KV compression.} Lossy methods quantize KV to fewer bits~\cite{liu2024kivi,hooper2024kvquant} or encode it into a compact bitstream~\cite{liu2024cachegen}, but they change model outputs. Lossless methods, including \sys, keep the outputs unchanged, and most of them exploit the low entropy of floating-point exponents. DFloat11~\cite{zhang2025dfloat11} entropy-codes the exponents of BF16 weights, and DietGPU~\cite{dietgpu} those of general floating-point data. SplitZip~\cite{guo2026splitzip} maps KV exponents to 4-bit codes to speed up KV transfer between prefill and decode nodes, and ZipServ~\cite{zipserv2026} uses a 3-bit exponent code with one table per layer. 
GAAC~\cite{gaac2026} and ZipFusion~\cite{zipfusion2026} keep the KV in GPU memory compressed and decompress it inside attention, which can be combined with a compressed host tier. LoomKV~\cite{zhu2026loomkv} compresses BF16 KV losslessly for LMCache's host DRAM and SSD tiers under write-through. Its records vary in size, so it allocates them at their exact length and reports that fixed-size slots lose most of its gain. \sys compresses at eviction under write-back, and its per-channel-class tables make almost every block fit a fixed-size slot at the full 1.40$\times$. ShadowServe~\cite{shadowserve2025} moves decompression to a SmartNIC because GPU decompression and decoding slow each other down, whereas \sys keeps it on the GPU and bounds its grid.

\section{Conclusion}
\label{sec:conclusion}

Agentic workloads reuse long prefixes repeatedly, and a host KV tier keeps their KV from being recomputed. We showed that serving performance depends mostly on the effective capacity of the server. The default write-through policy of most engines uses host memory inefficiently, because its host tier is inclusive of the GPU tier. We then presented \sys, a host KV tier that integrates lossless compression into write-back. Its fixed-length code and fixed-size slots enable the host tier to hold 1.4$\times$ as many tokens, and it stores and loads KV faster than native SGLang. On the SWE-bench trace, \sys meets the SLO with 2--2.9$\times$ less host memory than write-through.

\section*{Acknowledgments}
We used Claude (Opus 5.5 and Fable 5.2) to assist with implementing parts of the prototype and with editing the text and figures. The authors reviewed all AI-assisted content and take full responsibility for it.

\bibliographystyle{IEEEtran}
\bibliography{main}

\end{document}